\documentclass[preprint,12pt]{elsarticle}

\usepackage[utf8]{inputenc}
\usepackage{amsmath,amssymb,amsthm}
\usepackage{graphicx}
\usepackage{booktabs}
\usepackage[hidelinks]{hyperref}
\usepackage{xcolor}
\usepackage{siunitx}
\newcommand{\Rz}{\mathcal{R}_0}
\newcommand{\Av}{\mathcal{A}}
\newcommand{\dd}{\mathrm{d}}
\newcommand{\One}{\mathbf{1}}

\journal{Communications in Nonlinear Science and Numerical Simulation}

\begin{document}

\begin{frontmatter}

\title{Mean crowding bounds the epidemic threshold: spatial heterogeneity in a virtual outbreak}

\author[unesp]{Gabriel V. Vian\corref{cor1}}
\ead{gabriel.vian@unesp.br}
\cortext[cor1]{Corresponding author.}
\author[unesp]{Denise Cammarota}
\author[unesp]{Roberto A. Kraenkel}

\affiliation[unesp]{organization={São Paulo State University (UNESP), Institute of Theoretical Physics},
            addressline={Rua Dr. Bento Teobaldo Ferraz 271, Bloco II},
            city={São Paulo},
            postcode={01140-070},
            state={SP},
            country={Brazil}}
            
\begin{abstract}
In 2005 a programming error allowed a lethal effect, transmitted by proximity, to escape from a raid in the online game World of Warcraft and to spread through its capital cities. The transmission rule of this effect is documented. In a well-mixed city of Ironforge, this rule and the mean population of a census give a basic reproduction number $\Rz = 0.25$. We describe the density of players as the intensity of a shot-noise Cox process centred on the 114 service characters of the city. Players move by a Metropolis walk which keeps the crowds in place, and $\Rz$ is the spectral radius of the next-generation operator. When the transmission weight is fixed, we find that $\Rz$ decreases with mobility but stays above an annealed value set by the mean crowding, a second moment of the density similar to $\langle k^2\rangle/\langle k\rangle$ in networks. For Ironforge the mean crowding is about four times the average density, and $\Rz$ is between 1.45 and 2.42, with $\Rz \approx 1.8$ when the turnover of the contact disc is estimated from the walk. About a quarter of the players stand in less than 4\% of the area, where one infected character more than replaces itself. The deterministic epidemic becomes endemic, but when players are simulated one by one lasting transmission needs about 540 of them, a third more than the census mean of 405 but seven times fewer than in a uniform city. With fewer players it needs tighter crowds or repeated introductions.
\end{abstract}

\begin{highlights}
\item A documented virtual epidemic is subcritical in a well-mixed city ($\Rz=0.25$)
\item Crowds around 114 measured characters raise $\Rz$ to 1.5--2.4 in the same city
\item Mean crowding, a spatial analogue of $\langle k^2\rangle/\langle k\rangle$, sets a floor under $\Rz$
\item Movement that preserves the crowds does not bring $\Rz$ to its well-mixed value
\item Lasting outbreaks need seven times fewer players than in a uniform city
\end{highlights}


\end{frontmatter}

\section{Introduction}
\label{sec:intro}

On 13 September 2005 the online game World of Warcraft introduced a new raid. Its final boss cast a {\it{debuff}} called ``Corrupted Blood'', which damaged the target during a few seconds and passed to anyone standing close enough~\cite{wikipedia_cbi,wcwiki_debuff}. Companion pets that got infected carried the {\it{debuff}} out of the raid and into the capital cities, where it spread among players and non-player characters (NPC). This continued until the developers reset the servers and made pets immune, on 8 October~\cite{wikipedia_cbi}. Soon after, the incident started to be discussed as an epidemiological experiment~\cite{lofgren2007,balicer2007,boman2007}.

From the point of view of physics and mathematical modelling of infectious diseases, what makes this event interesting is that the transmission kernel is documented, something that never happens for a real pathogen, for which defining the notion of contact can be difficult (for example, in the case of respiratory pathogens). Every \qty{2}{s} an infected character hits every susceptible within ten yards, and this lasts for \qty{4}{s}~\cite{wcwiki_debuff,wowhead_spell}. Since the microscopic process (transmission mechanism) is given, one can ask which macroscopic conditions are needed for it to spread. A first naive estimate is inconsistent with epidemic spread: a census gives an average of about 405 players in the capital Ironforge~\cite[Fig.~22]{ducheneaut2006mass}, the only estimate that we found, which spread evenly over the city yields a basic reproduction number of $\Rz = 0.25$. For such an epidemic to spread, the city would need around 2{,}000 players, yet the outbreak effectively took place.

One possible explanation can be traced back to spatial heterogeneity: the players are not spread evenly. Instead, they queue in front of the auction house, the bank and the trainers, and a census even recorded idle characters left parked at specific locations~\cite{ducheneaut2006alone}. Because the threshold of a contact process depends on the density of hosts~\cite{bailey1980}, a population that clusters in some places cannot be described by a single homogeneous density.

Heterogeneity lowers epidemic thresholds. On networks, the threshold of the susceptible--infected--susceptible (SIS) process is $\langle k\rangle/\langle k^{2}\rangle$~\cite[Eq.~(1.14)]{pastorsatorras2002}, and in populations structured by activity $\Rz$ grows with the mean plus the variance over the mean~\cite[Eq.~(4.8), p.~374]{diekmann1990}. In spatial settings, transmission is favoured by clustering of hosts~\cite{vandenbosch2024}, by local high-risk sites~\cite{allen2008,fitzgibbon2017}, by crowded venues~\cite{chang2021} and by Lloyd's mean crowding~\cite{waters2012,lloyd1967}. What is particular about the Corrupted Blood effect is that the transmission rule, the mean population and the position of the crowds can all be traced to a source.

In this study, we set out to build the player density from the measured positions of the 114 service characters of the city. Players move according to a rule that keeps crowds fixed in place, and we compute $\Rz$ as the spectral radius of a next-generation operator. Our main results are the following: (i) if the number of infections per neighbour is held fixed, $\Rz$ decreases as players move faster but, in all our computations, stays above a floor set by the mean crowding, the density seen by a typical player, which is the spatial counterpart of $\langle k^{2}\rangle/\langle k\rangle$ in networks (Section~\ref{sec:bounds}); (ii) for Ironforge, these quantities change $\Rz = 0.25$ into values between $1.45$ and $2.42$, compatible with epidemic spread; (iii) faster walking also renews the occupants of an infected player's contact disc between the two pulses of an episode (the turnover of the disc); once this renewal is measured, $\Rz$ first rises and then falls with increasing mobility; (iv) the fate of a single introduction depends on its spatial location; (v) when players are simulated one by one, crowding still lowers the population needed for lasting transmission, by a factor of about seven, but at the estimated mean population of the city most outbreaks die out unless the crowds are tighter than in our base case or the infection keeps being introduced (Section~\ref{sec:abm}).

\section{Methods}
\label{sec:model}

\subsection{Transmission and the well-mixed population}
An infected character spreads the effect in discrete evaluations: at a rate $\nu$, it hits every susceptible character within a radius $r$, each with probability $p$. For the Corrupted Blood {\it{debuff}}, $\nu = 0.5$~s$^{-1}$, $r = 10$~yd and $p = 1$~\cite{wcwiki_debuff,wowhead_spell,lofgren2007}. The radius is the one listed for both effects of the spell~\cite{wowhead_spell}, and the rate assumes that the effect spreads once per two-second damage tick~\cite{wcwiki_debuff}. Averaged over a room of area $A$, this gives a per-pair transmission rate $\beta = \nu\pi r^{2}p/A$. These parameters, together with the other parameters of the model, their values and whether each is documented, measured or assumed, are listed in Table~\ref{tab:par} in ~\ref{app:par}. The game dynamics are summarised in \ref{app:game}.

No source records a per-contact probability; we assume $p = 1$ following Ref.~\cite[p.~626]{lofgren2007}, according to which the density of susceptible characters within the radius was ``\textit{the only apparent limit to transmission}''. A smaller $p$ would lower every reproduction number reported in this paper.

The effect lasts $\tau = 4$~s and deals about $150$ health points per second~\cite{wcwiki_debuff}, which is enough to kill low-level characters before it expires. These are the values of the original effect, 263--337 damage every 2~s for 4~s~\cite{wcwiki_debuff}. Every new infection starts at the full duration~\cite{wcwiki_debuff}, so a character with health $x$ is infectious for $\tau_\ell = \min\{\tau, x/d\}$.

For characters' health bar, we assume $x(\ell) = 60 + 3825\,[(\ell-1)/59]^{3/2}$ points at level $\ell$, which gives 3{,}885 at level 60, inside the 3{,}000--4{,}500 reported for level-60 characters at the time~\cite{wcwiki_debuff}.

We weighted the levels by the census distribution and by play time~\cite{ducheneaut2006mass}, and obtained a mean infectious period $\langle\tau\rangle = 3.67$~s; with this weighting, 13.5\% of the online players die within one episode. When deaths from other causes and returns from the graveyard (\ref{app:game}) are also taken into account, the fraction of players alive is $\Av = 0.833$. Neither rate was recorded: we assume one death from other causes every five minutes ($\mu = 1/300$~s$^{-1}$) and a one-minute walk back from the graveyard ($\sigma = 1/60$~s$^{-1}$), so that $\Av = \sigma/(\sigma+\mu)$. The returning character is susceptible: the effect left no immunity, and players who survived it went on to reinfect others~\cite{wcwiki_debuff}. NPCs cannot die, so they transmit the effect during the full \qty{4}{s}.

Averaged over the whole city, the basic reproduction number is
\begin{equation}
  \Rz^{\rm wm} = \beta\,\bigl(\Av N_p\langle\tau\rangle + N_n\tau\bigr),
  \label{eq:wm}
\end{equation}
the well-mixed model written out in \ref{app:wm}. It needs three numbers. The number of players, $N_p = 405$, is the mean population of Ironforge in the census of Ref.~\cite[Fig.~22]{ducheneaut2006mass}, in which automated characters sampled who was online on five servers every 5--15~min during 2005 and 2006. This number is an estimate of a typical population, read from a bar chart, and not a count made during the outbreak. It averages servers with high and low load and all hours of the day, so the city held more players than that on busy servers and at busy hours. We know of no record of the population of Ironforge in the weeks of the outbreak, and for this reason we vary $N_p$ in Sections~\ref{sec:sens} and \ref{sec:abm}. The number of NPCs, $N_n = 114$, is the number of service characters that we located on the game's pin maps, as described in the next subsection. The area, $A = 1.05\times10^{6}$~yd$^{2}$ (213 acres or 89 hectares, two roundings of one measurement that give $1.03$ and $1.06\times10^{6}$~yd$^{2}$), corresponds to an estimate of Ref.~\cite{potshot2007}, obtained from the map coordinates of the city's edges converted into distance by running time. We evaluate Eq.~(\ref{eq:wm}) in Section~\ref{sec:wmresult}.

\subsection{Where the players stay}

We aligned the ten service ``pin maps'' that the game database publishes for Ironforge~\cite{wowhead_ironforge} and identified 114 distinct NPCs. The uncertainty is 7--15~yd per position and 5\% in the scale (Fig.~\ref{fig:city}a).

Since players tend to gather around the characters that serve them such as a vendor, we took the player density as the intensity of a shot-noise Cox process~\cite{moller2003,cox1955} with centres at the measured positions $x_c$,
\begin{equation}
  \lambda_p(x) = N_p\Bigl[\frac{1-f}{A} + \frac{f}{N_n}\sum_{c=1}^{N_n}\varphi_s(x-x_c)\Bigr],
  \qquad
  \varphi_s(z) = \frac{\exp\!\bigl(-|z|^{2}/2s^{2}\bigr)}{2\pi s^{2}}.
  \label{eq:lambda}
\end{equation}
This is a particular case of the generalised construction of Ref.~\cite{moller2005}. Because the centres are fixed at the measured positions, the players form an inhomogeneous Poisson process with intensity $\lambda_p$~\cite{moller2004}: the number of players in a region $B$ is Poisson distributed with mean $\int_B\lambda_p$, independently for disjoint regions, much as if each player chose its place independently with probability proportional to $\lambda_p$.

In the base case we assume that all players belong to a crowd ($f = 1$) and that crowds have a width $s = 20$~yd. Both $f$ and $s$ are assumptions, varied in Section~\ref{sec:results}. With $s = 20$~yd, 86\% of a crowd stands within 40~yd of its central character (for a Gaussian, $P(R<2s) = 1-\exp(-2)$), and the density changes little across one contact disc ($s > r$); $f = 1$ assumes that every player in the city is there for a service. All characters attract equally, so that no character weighs more than its measured position. The density seen by a player chosen at random is Lloyd's mean crowding~\cite{lloyd1967},
\begin{equation}
  \lambda^{\ast} = \frac{\int\lambda_p^{2}}{\int\lambda_p} = \bar\lambda\,\bigl(1+\mathrm{CV}^{2}\bigr),
  \label{eq:crowding}
\end{equation}
where $\bar\lambda = N_p/A$ and CV is the coefficient of variation of $\lambda_p$ over the city. For Ironforge, we find $\lambda^{\ast} = 4.08\,\bar\lambda$.

\subsection{Crowd-preserving movement}
In line with in-game dynamics, we model players as walking agents and NPCs as fixed at certain specific locations. A plain random walk would destroy the crowds after some time, so we model movement following the Metropolis rule~\cite{metropolis1953,hastings1970} on a grid with spacing $H = 5$~yd. A player attempts to move to each neighbouring cell at rate $D/H^{2}$ and moves there with probability $\min\{1,\lambda_p(b)/\lambda_p(a)\}$. By detailed balance, $\lambda_p$ is stationary and in the continuum limit the generator of the walk corresponds to:
\begin{equation}
  \mathcal{L}u = D\,\nabla\!\cdot\!\bigl[\nabla u - u\,\nabla\ln\lambda_p\bigr],
  \label{eq:walk}
\end{equation}
that is, diffusion plus a drift towards the crowds. This corresponds to the ideal-free dispersal of Ref.~\cite{cantrell2010}.

In one episode (defined as the duration of the debuff on a player), a player moves about $\sqrt{16D}$~yd. We use $D = 3$~yd$^{2}$\,s$^{-1}$ as reference value, which corresponds to roughly 7~yd per episode, and we vary $D$ over four decades, from 0.1 to 1000~yd$^{2}$\,s$^{-1}$.

Mobility was not recorded, so there are no data about it available. We consider that a player queueing at a counter barely moves, while one who relocates by 50--100~yd every few minutes has $D \approx 75^{2}/(4\times150) \approx 9$~yd$^{2}$\,s$^{-1}$, the order-of-magnitude reasoning used for the diffusion of rabid foxes~\cite[Eq.~(2), p.~380]{kallen1985}; we take $D = 1$--$10$ as the plausible range. The grid spacing $H = 5$~yd is half the contact radius $r$, so a disc covers 13 cells; rescaled to cover exactly $\pi r^{2}$, this stencil reproduces the closed-form well-mixed value to 0.1\% on a uniform density.

\subsection{Spatial model and the basic reproduction number}

For each level group $i$ we follow the densities of susceptible ($S_i$), infected ($I_i$) and dead ($G_i$) players at every spatial location, and for each NPC the probability $I_c$ that it is infected as:
\begin{equation}
\begin{aligned}
  \partial_t S_i &= -\Lambda S_i + (1-\delta_i)I_i/\tau_i - \mu S_i + \sigma G_i + \mathcal{L}S_i,\\
  \partial_t I_i &= \Lambda S_i - I_i/\tau_i + \mathcal{L}I_i,\\
  \partial_t G_i &= \mu S_i + \delta_i I_i/\tau_i - \sigma G_i,\\
  \dot I_c &= \Lambda_c(1-I_c) - I_c/\tau.
\end{aligned}
  \label{eq:sigs}
\end{equation}
Here $\delta_i = 1$ for the groups that die within one episode, $\mu$ is the rate of ordinary death and $\sigma$ the rate of return from the graveyard. The corresponding forces of infection are:
\begin{equation}
\begin{aligned}
  \Lambda(x) &= \sum_i a_i\!\int_{|x-y|<r}\! I_i(y)\,\dd y + a_n\sum_c \One\{|x-x_c|<r\}\,I_c,\\
  \Lambda_c &= \sum_i (q_i/\tau_i)\int_{|x_c-y|<r}\! I_i(y)\,\dd y .
\end{aligned}
  \label{eq:force}
\end{equation}
Equation~(\ref{eq:wm}) is the well-mixed counterpart of these equations: it spreads both players and NPCs uniformly over the city and lets every infected character reach every susceptible one at the same rate $\beta$ (\ref{app:wm}). Spreading the players alone is not enough: with the NPCs at their measured positions and $f = 0$, $\Rz$ is still 0.37--0.54.

Three implicit modelling simplifications from real game dynamics are worth highlighting. First, players' health bars do not recover from damage (healing). Healing would lengthen the infectious period of low-level characters and raise $\Rz$: healing at a rate $h$ would lead to a net damage $d-h$, and at $h = 0.95\,d$ no character dies within an episode. $\Rz$ then rises by only 3--6\%, to $1.50$, $1.84$ and $2.56$ for the frozen, measured-turnover and remixing weights, because few of the players online in a capital die within one episode. Second, we do not model population dynamics and the player and NPC pool is considered closed (that is, no new players or NPCs enter the game pool while epidemic dynamics unfold). Thirdly, we consider that, after a given introduction, transmission inside the city unfolds independently, with no further epidemic introductions.

When we linearise around the disease-free state, new infections $F$ are separated from the loss and movement of infected players, $V = 1/\tau - \mathcal{L}$. Taking places as types, the next-generation matrix becomes an operator $K = FV^{-1}$ and $\Rz$ is its spectral radius~\cite{diekmann1990,wang2012}. We computed $\Rz$ by power iteration on 42{,}001 cells plus the 114 NPCs.

To see where transmission takes place, we also use the local reproduction number
\begin{equation}
  \Rz^{\rm loc}(y) = \nu p\langle\tau\rangle\Av\int_{|x-y|<r}\lambda_p(x)\,\dd x ,
  \label{eq:rloc}
\end{equation}
the number of players that one infected player would infect if it stayed at $y$ during its whole episode, with the remixing weight and counting players only. It is a column sum of the operator without movement, the ``next generation factor'' of Ref.~\cite[p.~366]{diekmann1990}.

The weight $a$ per neighbour depends on whether the second pulse of an episode finds new susceptibles or not. If the occupants of the disc are redrawn at each pulse (we call this case \emph{remixing}), then $a^{\rm rm} = \nu p$. If they stay in place (\emph{frozen} case), $a^{\rm fr} = q/\tau$, where $q$ is the probability of being hit at least once, i.e.\ the transmissibility of Ref.~\cite{newman2002}. The actual value lies between these two bounds and depends on the walk. To estimate it, we followed $10^{5}$ pairs formed by an infected player and a neighbour for \qty{2}{s} and measured the fraction $\rho$ still within reach. With $p = 1$ an episode of $\tau = 4$~s has two pulses, so each occupant of the disc yields on average $1 + (1-\rho)$ distinct infections, which gives
\begin{equation}
  a = a^{\rm fr} + (1-\rho)\,\bigl(a^{\rm rm}-a^{\rm fr}\bigr).
  \label{eq:turnover}
\end{equation}
All computations can be found in the accompanying notebook and scripts (see Data availability).

\section{Bounds on the reproduction number}
\label{sec:bounds}

In this section we consider only players (that is, no NPCs are modelled), with a single infectious period $\tau$ and a fixed weight $a$. Let $K_r$ be the integral operator with kernel $\One\{|x-y|<r\}$. The next-generation operator is then $K_D = a\Av\,M_\lambda K_r(\tau^{-1}-\mathcal{L})^{-1}$, where $M_\lambda$ is the multiplication by $\lambda_p$, and we write $\Rz(D)$ for its spectral radius. Two limits of $\Rz(D)$ are easy to picture. The arguments in this section are heuristic: we compute the two limits exactly, but the ordering between them is an assumption, which we state here because it gives a lower bound on $\Rz$ set by the crowding alone, and which we then check numerically. We leave a general treatment for future work.

Without movement ($D=0$), every infected player stays where it was infected, so the outbreak is driven by the most crowded places of the city. This gives the largest value, $\Rz(0)$.

With very fast movement ($D\to\infty$), an infected player visits the whole crowd during its infectious period and meets the crowding of the city as a typical player experiences it. The corresponding value is
\begin{equation}
  \Rz^{\infty} = a\tau\Av\,\pi r^{2}\lambda^{\ast}_r ,
  \qquad
  \lambda^{\ast}_r = \frac{\langle\lambda_p,K_r\lambda_p\rangle}{\pi r^{2}\!\int\lambda_p},
  \label{eq:rinf}
\end{equation}
where $\lambda^{\ast}_r$ is the mean crowding seen through the contact disc: the density of other players within distance $r$, averaged over players rather than over space.

Between the two limits, faster movement spreads an infected player more evenly over the crowd and dilutes the densest places. We assume that $\Rz(D)$ decreases with $D$ and stays between its limits,
\begin{equation}
  \Rz^{\infty} \;\le\; \Rz(D) \;\le\; \Rz(0).
  \label{eq:bounds}
\end{equation}
Two facts support this assumption. In reaction--diffusion SIS models with spatially varying transmission, $\Rz$ has been proved to decrease as the diffusion rate of infected individuals grows~\cite{allen2008}, and Eq.~(\ref{eq:bounds}) holds in every case we computed. What differs from those models is the limit of fast movement: there the transmission rate varies in space and $\Rz$ goes to its spatial average, whereas here the heterogeneity is in the hosts and the walk preserves it, so the limit is set by the mean crowding of the hosts. For Ironforge (players only, remixing) the two limits are $\Rz^{\infty} = 0.739$ and $\Rz(0) = 1.94$.

If $\lambda_p$ varies little over a distance $r$, the mean crowding through the disc reduces to Lloyd's mean crowding, $\lambda^{\ast}_r\simeq\lambda^{\ast} = \bar\lambda\,(1+\mathrm{CV}^{2})$ [Eq.~(\ref{eq:crowding})], and
\begin{equation}
  \Rz^{\infty} \simeq (1+\mathrm{CV}^{2})\,a\tau\Av\,\pi r^{2}\bar\lambda ,
  \label{eq:rinfcv}
\end{equation}
the well-mixed value for players multiplied by $1+\mathrm{CV}^{2}$. A typical player sees a crowd at least as dense as the average, and denser the more unevenly the players are spread. A model that uses only the average density underestimates $\Rz$.

In our computations no amount of mobility brings $\Rz$ below $\Rz^{\infty}$. Movement averages over the position of each infected player, but the density that this player samples is still the quenched density of the crowds. The factor $1+\mathrm{CV}^{2}$ between $\Rz^{\infty}$ and the well-mixed value depends only on how the players are arranged in space. It plays the role of $\langle k^{2}\rangle/\langle k\rangle$ in networks~\cite[Eq.~(1.14)]{pastorsatorras2002} and of the mean plus variance over mean in Ref.~\cite[Eq.~(4.8), p.~374]{diekmann1990}.

All of the above assumes that $a$ is fixed. If mobility also renews the occupants of the disc, $a$ increases with $D$ through Eq.~(\ref{eq:turnover}), and $\Rz$ can then exceed its value without movement, as we show in Section~\ref{sec:results}. Including the level groups and the NPCs adds types to $K$. For the frozen and remixing weights we still find the chain of inequalities (\ref{eq:bounds}) and the decrease with $D$ (Table~\ref{tab:main}, Fig.~\ref{fig:sens}b).

\section{Results}
\label{sec:results}

\begin{table}[t]
\centering\small
\caption{Basic reproduction number of Ironforge with the same 405 players, 114 NPCs and pathogen. Last rows: every position and the map scale perturbed by their measurement errors, twelve times (mean $\pm$ s.d., range). Without movement the measured turnover equals the frozen value ($\rho=1$).}
\label{tab:main}
\begin{tabular}{@{}lccc@{}}
\toprule
model & frozen & measured turnover & remixing \\
\midrule
well-mixed, Eq.~(\ref{eq:wm}) & \multicolumn{3}{c}{$0.254$} \\
infinitely fast movement, $\Rz^{\infty}$ & $0.586$ & -- & $0.982$ \\
spatial, $D = 3$ yd$^2$\,s$^{-1}$ & $1.453$ & $1.758$ & $2.416$ \\
no movement, $\Rz(0)$ & $1.569$ & -- & $2.572$ \\
\midrule
spatial, positions with error & $1.55\pm0.19$ & $1.86\pm0.21$ & $2.53\pm0.28$ \\
 & $[1.29,\,1.81]$ & $[1.56,\,2.16]$ & $[2.13,\,2.94]$ \\
\bottomrule
\end{tabular}
\end{table}

\subsection{The well-mixed city}
\label{sec:wmresult}
With these inputs, Eq.~(\ref{eq:wm}) gives $\Rz^{\rm wm} = 0.254$: averaged over the city, an infected character infects about a quarter of a new one before the effect ends, and the epidemic should die out. The value is far from the traditional epidemic threshold. Ironforge would need $N_p \approx 2{,}040$ players, five times its mean population, or the same characters packed into a quarter of its area. Put another way, characters spread evenly over the city would stand about 25~yd apart, twice the 12.5~yd at which an infected character just replaces itself. Neither healing nor a larger number of NPCs change this conclusion (\ref{app:wm}). Equation~(\ref{eq:wm}) also lets NPCs infect each other, which never happens in the spatial model because no two of the measured positions lie within $r$ of each other. Without that route $\Rz^{\rm wm}$ is $0.24$, so the comparison below is not driven by the NPCs. The rest of this section shows that the arrangement of the players around the NPCs is enough to bring $\Rz$ above one.

\subsection{Reproduction number of Ironforge}

\begin{figure}[t]
\centering
\includegraphics[width=\textwidth]{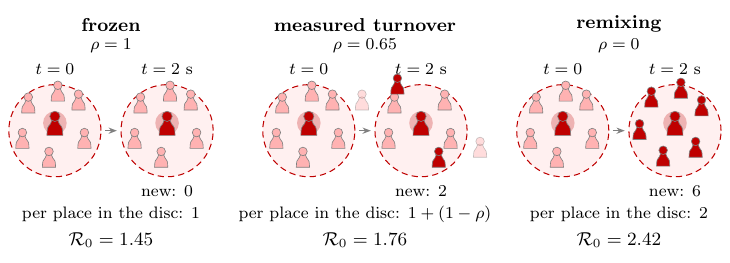}
\caption{Why the reproduction number depends on how the occupants of the contact disc change between the two pulses of an episode. At $t = 0$ the infected player (centre) hits every character in its disc (light red). At $t = 2$~s, in the frozen case ($\rho = 1$), the disc holds the same characters, already infected, and nothing new happens; in the remixing case ($\rho = 0$), all of them have been replaced by susceptibles, which are hit (dark red). With the turnover measured on the walk, a fraction $\rho = 0.65$ stays, and the rest is replaced. The values of $\Rz$ are those of Ironforge (Table~\ref{tab:main}).}
\label{fig:turnover}
\end{figure}

With the measured positions, the operator gives two values that bracket the real one (Table~\ref{tab:main}). They differ in what an infected player finds at the second pulse of its episode, two seconds after the first (Fig.~\ref{fig:turnover}). If its neighbours have not moved (frozen case), the second pulse meets the same characters, which are already infected, and adds no new cases; then $\Rz = 1.45$. If the neighbours are all replaced by new ones (remixing case), the second pulse infects as many characters as the first, and $\Rz = 2.42$.

The walk decides where the real value lies between these two. We measured this directly: we drew $10^{5}$ pairs, each formed by an infected player and a neighbour within 10~yd, let them follow the walk for two seconds with $D = 3$~yd$^{2}$\,s$^{-1}$, and counted the pairs still within reach. For players this fraction is $\rho = 0.65$. For NPCs it is higher, $0.77$, because an NPC stays in place and only its neighbour walks. Each place in the disc then yields $1 + (1-\rho)$ infections per episode instead of one or two, which is Eq.~(\ref{eq:turnover}), and the operator gives $\Rz = 1.76$. This is about seven times the well-mixed value of Section~\ref{sec:wmresult}, and it is the reference value in the rest of the paper.

The annealed values $0.59$ and $0.98$ are already between two and four times $\Rz^{\rm wm}$, as expected from the mean crowding. The remaining increase comes from chains of infection that stay where they started, concentrating in the densest crowds.

We also checked how robust these numbers are. We perturbed every position by its measurement error and the scale by 5\%, and in all replicates $\Rz$ stayed above $1.29$. Another choice of domain, taking as the city all points within 96~yd of a character instead of seven equal-area pieces, changes $\Rz$ by $-3.4\%$ in the frozen case and $-3.7\%$ in the remixing case.

\begin{figure}[t]
\centering
\includegraphics[width=\textwidth]{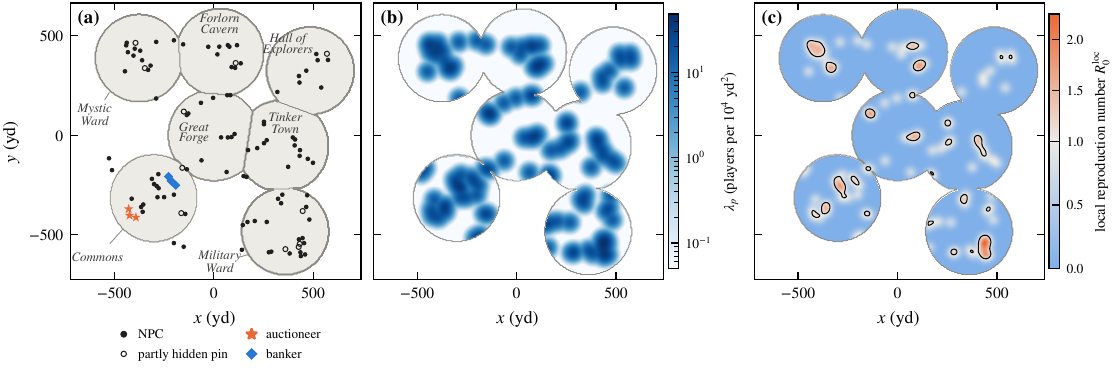}
\caption{The city of Ironforge. (a) The 114 service characters measured on the game's maps, on the computational domain (seven equal-area pieces around the characters of each district); the eight pins outside it were moved to the nearest cell inside. (b) Player density $\lambda_p$, Eq.~(\ref{eq:lambda}), for $f=1$, $s=20$~yd. (c) Local reproduction number (remixing, players only): blue below one, orange above; black line: level one.}
\label{fig:city}
\end{figure}

Figure~\ref{fig:city}c maps the local reproduction number of Eq.~(\ref{eq:rloc}). It is larger than one in only 3.6\% of the area, but 25.6\% of players stand in these regions. Its maximum, 2.25, is reached among the battlemasters of the Military Ward. Averaged over the area, it gives back the well-mixed value for players (0.18), apart from boundary effects; averaged over the players, it gives exactly $\Rz^{\infty}$ of Eq.~(\ref{eq:rinf}) (0.74). The city as a whole can therefore be above threshold even though most of its area is below~\cite{allen2008,fitzgibbon2017}.

\subsection{Sensitivity analysis}
\label{sec:sens}
\begin{figure}[t]
\centering
\includegraphics[width=0.82\textwidth]{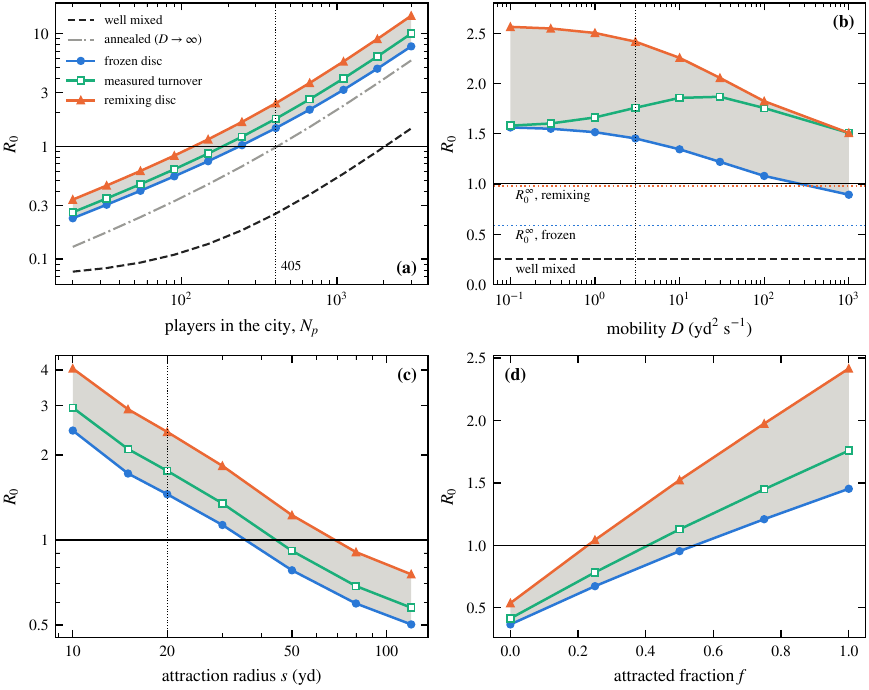}
\caption{Sensitivity of $\Rz$. Dependence on (a) the number of players (dotted: the census mean, 405), (b) mobility, (c) the width $s$ of the crowds and (d) the fraction $f$ of players attracted. Shading: between the frozen and remixing bounds.}
\label{fig:sens}
\end{figure}

In a well-mixed city the classical threshold is reached at $N_p\approx2{,}040$ players. The spatial model needs much less: 120 players with remixing, 240 in the frozen case, and about 180 with the measured turnover. The estimated mean of 405 players is thus 1.7 to 3.4 times the population at which $\Rz = 1$ (Fig.~\ref{fig:sens}a); Section~\ref{sec:abm} gives the population needed for an epidemic to last when players are counted one by one.

As expected for a fixed weight (Section~\ref{sec:bounds}), mobility lowers both the frozen and the remixing scenario values. The frozen value, however, stays above one until $D\approx100$~yd$^{2}$\,s$^{-1}$, which corresponds to a displacement of 40~yd per episode. With the measured turnover the behaviour is different: $\Rz$ first increases, because the disc is renewed between pulses, and reaches $1.87$ at $D = 30$, which is above the value without movement ($1.57$). For larger $D$ it decreases, as infected players are carried out of the crowds (Fig.~\ref{fig:sens}b).

Concerning the crowds themselves, $\Rz$ remains above one as long as their width is smaller than $s\approx36$~yd (frozen), $45$~yd (measured turnover) or $69$~yd (remixing). The fraction of attracted players must be at least 55\%, 41\% and 23\% respectively (Fig.~\ref{fig:sens}c,d).

\subsection{Endemic state and introductions}
The Corrupted Blood effect does not render survivors immune, so they can be infected again immediately after a new contact with an infected individual. Dead characters also come back as susceptible, so above threshold the deterministic system described by Eqs.~(\ref{eq:sigs})--(\ref{eq:force}) goes to an endemic state, and there is no final size in the same sense as in traditional epidemic models.

\begin{figure}[t]
\centering
\includegraphics[width=0.82\textwidth]{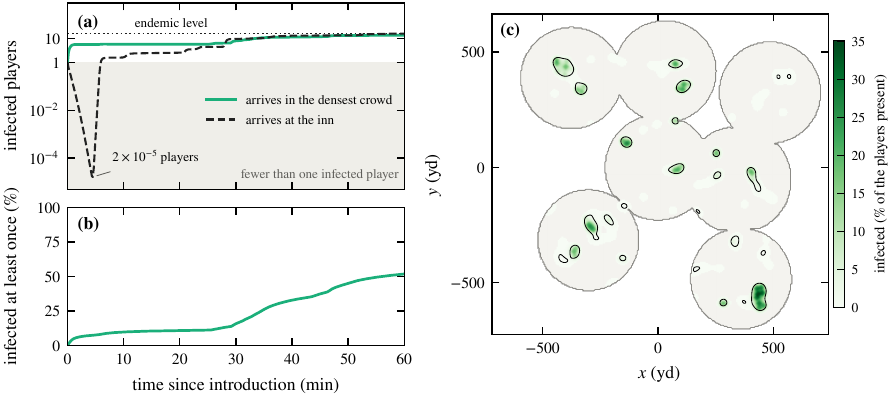}
\caption{The epidemic above threshold (measured turnover, $D=3$~yd$^2$\,s$^{-1}$). (a) Players infected after one infected character arrives in the densest crowd (solid) or at the inn (dashed); shaded: fewer than one player; dotted: endemic level. (b) Share of the players infected at least once (introduction in the crowd). (c) Endemic share of the players present at each place who are infected; black lines: $\Rz^{\rm loc}=1$.}
\label{fig:epi}
\end{figure}

With the measured turnover, $3.9\%$ of the players are infected at any given moment ($15.8$ out of 405), together with $6.7\%$ of the NPCs (bounds: $1.6\%$ and $10.9\%$). About $14{,}800$ infections happen per hour. The effect causes around $1{,}040$ deaths per hour, all of them among the $13.5\%$ of players whose characters die within one episode. In agreement with Fig.~\ref{fig:city}c, $88\%$ of the infections take place where $\Rz^{\rm loc}>1$ (Fig.~\ref{fig:epi}c).

The place where the infection is introduced turns out to be decisive. When one infected character arrives at the inn of The Commons, where $\Rz^{\rm loc} = 0.46$, the expected number of infected characters after 4.5~min is $2.5\times10^{-5}$. In this early phase the equations are linear, and their solution gives the mean of the corresponding branching process. By Markov's inequality, the probability that the chain is still alive is then at most this number. The later rise of the deterministic curve (Fig.~\ref{fig:epi}a, dashed) is an artefact that comes from carrying fractions of a player. If instead the same character arrives in the densest crowd ($\Rz^{\rm loc} = 2.25$), the epidemic starts right away in these equations: after 30~min $16\%$ of the players have been infected at least once, and after one hour this number reaches $52\%$ (Fig.~\ref{fig:epi}a,b). The increase happens in steps, which we attribute to the epidemic reaching successive crowds. The passages from one crowd to the next also involve small numbers of infected players, so the duration given by the deterministic model should be seen only as indicative (Section~\ref{sec:abm}).

\subsection{Discrete ticks and individual players}
\label{sec:abm}
Equations~(\ref{eq:sigs})--(\ref{eq:force}) replace the ticks of the effect by a constant rate and the players by a density. We checked both simplifications.

First, the ticks. No source states when the first one falls after an infection, so we computed the next-generation operator tick by tick for several schedules: an infected character hits its disc at the given times, walks in between, and finds a fraction $1-\rho$ of new neighbours at each later tick. For all of them, even with a single tick, $\Rz$ stays above one, between $1.34$ and $2.24$ (Table~\ref{tab:abm}).

Second, the players. We simulated the 405 players and the 114 NPCs one by one, with the same walk, levels, deaths and returns, and with ticks 2 and 4~s after each infection. With twenty times more characters, each hit with a probability twenty times smaller, the simulation keeps $8.9\%$ of the players infected, close to the $10.9\%$ of the equations with the remixing weight. At the estimated population of 405 the result is different. Even in the densest crowd an infected player has on average only $1.2$ living players within reach, so a chain of infections soon runs out of susceptible neighbours and ends by chance. The equations cannot show this, because they describe the limit in which every infected player has many others within reach. It is well known that models with discrete individuals can disagree with their equations~\cite{durrett1994}, and that real diseases such as measles die out in communities that are too small~\cite{keeling1997}. When one infected player arrives in the densest crowd, transmission is still active after 5, 10 and 60~min in $39\%$, $23\%$ and $1\%$ of 4{,}000 runs, and on average $5\%$ of the players are ever infected.

Table~\ref{tab:abm} gives the population $N_{1/2}$ at which half of the runs, started with one fifth of the players infected, are still active after 30~min. It is about 540 players in the base case, only a third more than the estimated mean of 405. Since that mean averages busy and quiet servers and hours, the city may well have held 540 players at busy times. From about 700 players on, nearly all runs last ($98\%$ with 700 and all of them with 800), as in the equations. In a uniform city $N_{1/2}$ is 3{,}670, so crowding lowers it by a factor of about seven, somewhat less than the factor of 9 to 17 found for $\Rz=1$ in Section~\ref{sec:sens}. The value for Ironforge depends on details that the sources do not settle: it goes from 380 players, if a new hit renews the effect~\cite{wcwiki_debuff} and healing keeps the players alive, to 1{,}320 if the effect has a single tick. Healing alone changes it little, to 480, as it does for $\Rz$ (Section~\ref{sec:model}). It also depends on the width of the crowds: with $s = 15$~yd it is 420 players, about the census mean, and with $s = 10$~yd it is 280, and all runs with 405 players are still active after 30~min.

In these runs the infection is introduced only at the start. In the game it was probably introduced many times, because companion pets carried the effect out of the raid until the developers made them immune, and because some players took it to the large cities on purpose, to infect as many others as they could~\cite{boman2007,wikipedia_cbi}. We repeated the simulation with 405 players and new infections of random players at regular intervals. With one every ten minutes, each introduction keeps transmission active for about $35$~s on average, against $5$~s in a uniform city. With one per minute, transmission is active during $45\%$ of the time, against $8\%$ in a uniform city, and during $76\%$ with $s = 15$~yd or $83\%$ if hits renew the effect and healing keeps the players alive.

\begin{table}[t]
\centering\small
\caption{Discrete ticks and individual players. Top: $\Rz$ of the next-generation operator with ticks at the given times after infection ($D=3$~yd$^2$\,s$^{-1}$, measured turnover). Bottom: population $N_{1/2}$ at which half of the runs are still active after 30~min (200 runs per population, 20 for the uniform city; linear interpolation, rounded to 10). Unless stated, ticks fall at 2 and 4~s, a hit on an infected character has no effect, $s=20$~yd and $D=3$~yd$^2$\,s$^{-1}$.}
\label{tab:abm}
\begin{tabular}{@{}lc@{\hspace{2em}}lc@{}}
\toprule
ticks (s) & $\Rz$ & ticks (s) & $\Rz$ \\
\midrule
0 and 2 & $1.94$ & 0 only & $1.63$ \\
1 and 3 & $1.82$ & 2 only & $1.44$ \\
2 and 4 & $1.74$ & 4 only & $1.34$ \\
0, 2 and 4 & $2.24$ & & \\
\midrule
individual players & $N_{1/2}$ & individual players & $N_{1/2}$ \\
\midrule
base case & 540 & $D=1$ & 480 \\
ticks at 1 and 3~s & 780 & $D=10$ & 550 \\
one tick, at 2~s & 1{,}320 & $s=15$~yd & 420 \\
healing, hits do not renew the effect & 480 & $s=10$~yd & 280 \\
hits renew the effect, healing & 380 & uniform city & 3{,}670 \\
hits renew the effect, no healing & 950 & & \\
\bottomrule
\end{tabular}
\end{table}

\section{Discussion}
\label{sec:discussion}

In this study we modelled the Corrupted Blood outbreak in Ironforge, an epidemic whose transmission rule is well-documented both in terms of time and distance. With the census population and the documented area, a well-mixed model gives $\Rz^{\rm wm} = 0.25$, and the arrangement of the players in crowds is enough to bring $\Rz$ above one. This does not show that crowding was necessary for the historical outbreak, which repeated introductions or a larger population could also have fed. It shows that the spatial heterogeneity that homogeneously mixed models leave out can change the conclusion of the model, from subcritical to supercritical, and not only its details.

The effect stayed in the game for more than three weeks, from 13 September to 8 October~\cite{wikipedia_cbi}, while in our simulations one introduction usually dies out with 405 players. The two are compatible, because several conditions that the equations leave out favour a longer outbreak. The raid could keep producing new introductions, and crowding makes each of them last longer. Some of these introductions were deliberate: there were players who caught the effect on purpose and carried it to crowded places~\cite{boman2007,wikipedia_cbi}, which are the places where an introduction is most likely to grow. The population is also uncertain. The 405 players are an average over servers and hours and not the number present during the outbreak, so the city was fuller than that part of the time, and about 540 players are enough for transmission to last. The outbreak itself may have brought more people, since players are reported to have gathered in Ironforge out of curiosity~\cite{boman2007}, and they may have stood closer to each other than in our base case. Healing alone matters little, but if each new hit renews the effect, as documented~\cite{wcwiki_debuff}, healing lets an infected player carry it for much longer than \qty{4}{s}. No source records how often each of these happened, so we cannot say which one mattered most. What the model suggests is a series of outbreaks, restarted from outside and amplified by the crowds, rather than one uninterrupted epidemic inside the city.

Our spatial model has four key elements: the documented transmission rule, with deaths that depend on the level of each player; a player density built as a shot-noise Cox process around the 114 service characters that we located on the game's maps; a walk that lets players move without dissolving the crowds; and the NPCs as immobile disease hosts. The reproduction number, computed as the spectral radius of the next-generation operator, lies between 1.45 and 2.42, and is about 1.8 with the turnover measured on the walk, seven times the well-mixed value.

We parametrized the model entirely from sources independent of the outcome: no parameter was fitted to the outbreak, unlike in most epidemic models. We took the transmission rule and the damage from the documentation of the spell, the population and its levels from a census of the game's servers, and the positions of the 114 service characters of Ironforge from ten pin maps of the game, which we aligned and read character by character. The few quantities that no source records are stated as assumptions and varied (\ref{app:par}). The fact that $\Rz$ comes out above one is a prediction of the model, not an input to it.

In Corrupted Blood, transmission depends on density in a straightforward way. An infected character infects whoever is inside a disc of fixed radius, so $\Rz$ depends on the density around the characters that transmit. When we choose a player instead of a place, each location is weighted by how many players are there, and for this reason the density enters squared. In Ironforge, this second moment multiplies the effective density by four. That alone is enough to take $\Rz$ from four times below one up to about one, even before considering that chains of infection concentrate in the crowds.

In reaction--diffusion models where transmission varies in space, fast diffusion drives $\Rz$ to its spatial average~\cite{allen2008}. Our case is different because the heterogeneity is in the hosts and the walk preserves it, so for fast movement $\Rz$ goes to $\Rz^{\infty}$ and does not go back to $\Rz^{\rm wm}$. In this sense, the increase from $\Rz^{\rm wm}$ to $\Rz^{\infty}$ can be attributed to the spatial arrangement of the crowds, while the further increase up to $\Rz(0)$ only appears when players are slow enough to stay in the crowd where they were infected. How movement changes $\Rz$ in general, for other infectious periods, contact kernels and patterns of movement, is left for future work.

Our model has several limitations. The number of players is an estimate from a census and not a count made during the outbreak, and the width of the crowds, the fraction of attracted players and the mobility were not measured. The thresholds given above indicate how much these parameters can change before the conclusion changes. We only included the service characters, so 114 is a lower bound for the number of NPCs; this makes our conclusion conservative, since more NPCs would increase $\Rz$. We also considered a closed population and deterministic dynamics: Eqs.~(\ref{eq:sigs}) follow the expected density of players in each state and at each place. With around 16 infected players spread over the crowds, the actual process is far from these averages, and Section~\ref{sec:abm} shows the consequence: with individual players the local chains of infection often die out, and with 405 players the endemic state of the equations is usually not sustained unless the crowds are tighter than $s = 20$~yd or the infection is introduced again, as pets coming from the raid could do. The endemic state and the times in Fig.~\ref{fig:epi} should be read as those of a large population with the same crowding.

The inputs of the model, namely the positions of the attractors, the number of individuals and a contact distance, are also available for shops, stations or hospital wards. In principle, the crowding factor and the bounds can be computed before any epidemic is observed, which is the kind of use for which virtual epidemics were first proposed~\cite{lofgren2007}.

\section{Conclusions}
\label{sec:conclusions}

We modelled the Corrupted Blood epidemic of 2005, a natural epidemiological experiment in which the rule of transmission is documented. A well-mixed Ironforge is far below the epidemic threshold ($\Rz = 0.25$), but in our model the city with its crowds is above it ($\Rz \approx 1.8$). The quantity responsible for this difference is the mean crowding, a second moment of the host density that the well-mixed model replaces by the first moment. Since no parameter was fitted to the outbreak, $\Rz > 1$ is a prediction of the model, not an input to it. When players are counted one by one, lasting transmission needs about 540 of them, about seven times fewer than in a uniform city. This is a third more than the 405 players that a census gives on average, an estimate that does not tell how many were in the city during the outbreak, and tighter crowds bring the number needed below it. Repeated introductions, such as those from the raid, can keep transmission going with fewer players.

\section*{CRediT authorship contribution statement}
\textbf{Gabriel V. Vian:} Conceptualization, Methodology, Software, Formal analysis, Data curation, Visualization, Writing -- original draft. \textbf{Denise Cammarota:} Conceptualization, Visualization, Writing -- review \& editing. \textbf{Roberto A. Kraenkel:} Conceptualization, Supervision, Visualization, Writing -- review \& editing.

\section*{Declaration of competing interest}
The authors declare that they have no known competing financial interests or personal relationships that could have appeared to influence the work reported in this paper.

\section*{Funding}

This work was supported by the Coordenação de Aperfeiçoamento de Pessoal de Nível Superior - Brasil (CAPES) grant number 88887.142306/2025-00.

Denise Cammarota acknowledges funding from CNPq (404084/2022-2).
 
Roberto André Kraenkel acknowledges funding from FAPESP (2021/14335-0) and CNPq (315641/2021-5).

The funders had no role in the design of the study, the analysis, the writing of the paper or the decision to submit it.

\section*{Data availability}
The positions of the 114 characters and a Jupyter notebook that reproduces the numbers and figures of this paper, together with the code of the tick-by-tick and individual-player computations of Section~\ref{sec:abm} (folder \texttt{benchmark}), are available at \url{https://github.com/G-Vian/corrupted-blood-ironforge.git}.

\section*{Declaration of generative AI and AI-assisted technologies in the manuscript preparation process}
During the preparation of this work, the authors used Google Gemini (version 3.1) to assist with literature searching, numerical checks of the derivations (testing codes to confirm the consistency of the derived results), organizing the code repository and language editing. After using these tools, the authors reviewed and edited the content as needed and take full responsibility for the content of the published article.

\section*{Acknowledgements}
This study was financed in part by the Coordenação de Aperfeiçoamento de Pessoal de Nível Superior - Brasil (CAPES) - Finance Code 001 (ROR: 00x0ma614). For open access purposes, the authors have applied a CC BY public copyright license to any Author Accepted Manuscript (AAM) version arising from this submission.

World of Warcraft is a trademark of Blizzard Entertainment, Inc. This work is not affiliated with, sponsored or endorsed by Blizzard Entertainment. All game information used here, namely the parameters of the effect and the positions of the service characters of Ironforge, was taken from publicly available community sources~\cite{wowhead_spell,wowhead_ironforge,wcwiki_debuff}; no data were provided by the company. We thank the players who documented the 2005 incident and the contributors to these databases.
\bibliographystyle{elsarticle-num}
\bibliography{refs}
\appendix
\setcounter{table}{0}
\renewcommand{\thetable}{\Alph{section}.\arabic{table}}

\section{Model parameters}
\label{app:par}

Table~\ref{tab:par} lists the parameters of the model, their values and how each value was obtained. We use five labels. A {documented} value is stated in a public source on the game or in a published study. A {measured} value was obtained in this work. An {inferred} value follows from documented ones through one stated assumption. An {assumed} value is a modelling choice. A {numerical} value sets the discretisation and has no physical meaning.

Of the assumed values, the attracted fraction $f$, the width of the crowds $s$ and the diffusivity $D$ are varied in Section~\ref{sec:results}; $p$, $x(\ell)$ and $\Av$ are kept fixed.

\begin{table}[ht]
\centering\footnotesize
\caption{Parameters of the model.}
\label{tab:par}
\begin{tabular}{@{}lllp{5.6cm}@{}}
\toprule
Symbol & Value & Status & Source or justification \\
\midrule
\multicolumn{4}{@{}l}{\emph{Transmission}} \\
$r$ & 10 yd & documented & effect radius of the spell~\cite{wowhead_spell} \\
$\nu$ & 0.5 s$^{-1}$ & inferred & one spread per 2-s damage tick~\cite{wcwiki_debuff} \\
$p$ & 1 & assumed & no limit to transmission reported~\cite[p.~626]{lofgren2007} \\
$\tau$, $d$ & 4 s, 150 hp\,s$^{-1}$ & documented & 263--337 damage per 2 s, for 4 s~\cite{wcwiki_debuff} \\
\addlinespace
\multicolumn{4}{@{}l}{\emph{Players}} \\
$x(\ell)$ & power law (Sec.~\ref{sec:model}) & assumed & 3{,}000--4{,}500 health at level 60~\cite{wcwiki_debuff} \\
level mix & online census & documented & levels and play time~\cite[Fig.~2]{ducheneaut2006mass} \\
$\Av$ & 0.833 & assumed & one death per 5 min, 1-min return \\
$N_p$ & 405 & documented & mean of a census, not a count during the outbreak~\cite[Fig.~22]{ducheneaut2006mass} \\
\addlinespace
\multicolumn{4}{@{}l}{\emph{City and crowds}} \\
$A$ & $1.05\times10^{6}$ yd$^{2}$ & documented & area of the city~\cite{potshot2007} \\
$N_n$, $x_c$ & 114 positions & measured & ten service pin maps~\cite{wowhead_ironforge}; precision 7--15 yd \\
$f$, $s$ & 1, 20 yd & assumed & varied in Fig.~\ref{fig:sens}c,d \\
$D$ & 3 yd$^{2}$\,s$^{-1}$ & assumed & plausible range 1--10; varied in Fig.~\ref{fig:sens}b \\
\addlinespace
\multicolumn{4}{@{}l}{\emph{Numerics}} \\
$H$ & 5 yd & numerical & grid step, half the contact radius \\
\bottomrule
\end{tabular}
\end{table}

\section{The game mechanics used in the model}
\label{app:game}
\setcounter{figure}{0}\setcounter{table}{0}

This appendix summarises the parts of World of Warcraft that enter the model, as they were in September 2005.

\begin{figure}[ht]
\centering
\includegraphics[width=\textwidth]{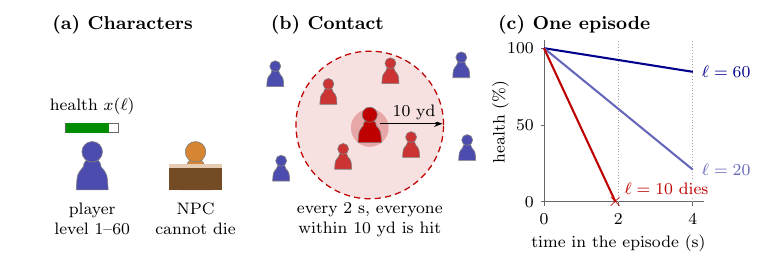}
\caption{Game mechanics used in the model. (a) A player has a level and a health bar; an NPC stays at its post and cannot die. (b) An infected character (centre) hits every character within 10~yd at each damage tick. (c) Health during one episode at $d = 150$ health points per second, as a fraction of the maximum $x(\ell)$: level-60 and level-20 characters survive the four seconds, while a level-10 character dies after 1.9~s.}
\label{fig:game}
\end{figure}

\paragraph{Characters} Each person controls one character, a \emph{player}. The game itself controls the non-player characters (NPCs), among them the vendors, trainers, bankers and auctioneers of the cities. A player has a level between 1 and 60, the maximum at the time, and a health bar whose maximum grows with the level; we use the curve $x(\ell)$ of Section~\ref{sec:model}. NPCs stay at their posts and cannot die (Fig.~\ref{fig:game}a).

\paragraph{The effect} Corrupted Blood was a \emph{debuff}, a temporary harmful effect placed on a character. It removed 263--337 health points every two seconds for four seconds, and at every damage tick it passed to all characters within 10~yd of its carrier~\cite{wcwiki_debuff,wowhead_spell} (Fig.~\ref{fig:game}b). A character that received it again started a new four-second episode~\cite{wcwiki_debuff}. In the model we spread the damage evenly, at $d = 150$ health points per second, so a character with health $x$ carries the effect for $\tau_\ell = \min\{\tau, x/d\}$: a high-level character survives the episode and a low-level one dies before it ends (Fig.~\ref{fig:game}c). With our health curve, players up to level 16 die within one episode.

\begin{figure}[ht]
\centering
\includegraphics[width=\textwidth]{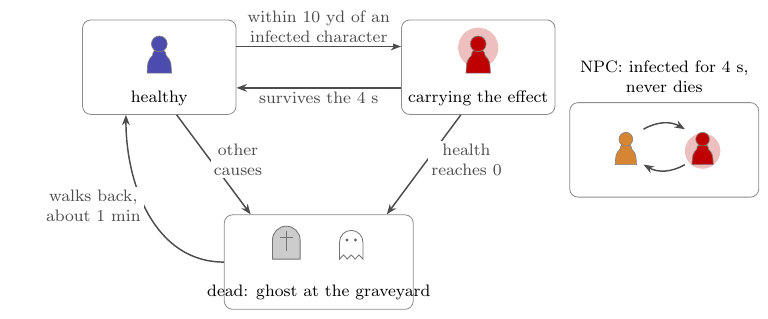}
\caption{Life cycle of a character in the city. A player is infected when within 10~yd of an infected character, survives the episode or dies, and a dead player returns as a susceptible after walking back from the graveyard. Players also die from other causes. An NPC alternates between susceptible and infected and never dies. \ref{app:wm} turns these transitions into rate equations (Fig.~\ref{fig:wm}).}
\label{fig:cycle}
\end{figure}

\paragraph{Death and the graveyard} A player whose health reaches zero dies, appears as a ghost at the nearest graveyard and must walk back to the body to return to life. We take one minute for this walk ($\sigma = 1/60$~s$^{-1}$). Players also die from other causes, which we take to happen once every five minutes ($\mu = 1/300$~s$^{-1}$). A player who survives an episode, or returns from the graveyard, can be infected again: the effect left no immunity~\cite{wcwiki_debuff}. An infected NPC carries the effect for the full four seconds, stays at its post and then becomes susceptible again (Fig.~\ref{fig:cycle}).

\paragraph{What the model leaves out} Players could heal themselves and each other with spells and potions; the model ignores healing, and Section~\ref{sec:model} shows that this changes $\Rz$ by only 3--6\%. It also ignores the companion pets that brought the effect into the cities, since we follow transmission inside a city only.

\section{The well-mixed model}
\label{app:wm}
\setcounter{figure}{0}\setcounter{table}{0}

\begin{figure}[ht]
\centering
\includegraphics{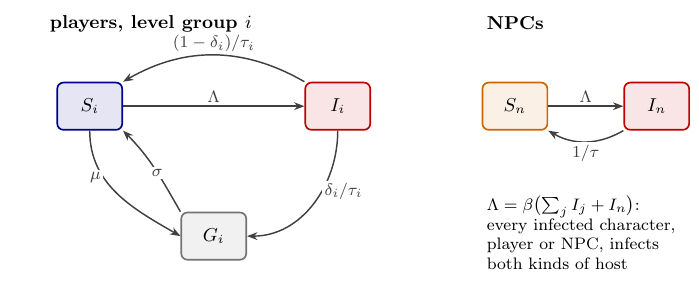}
\caption{Compartments of the well-mixed model, Eq.~(\ref{eq:wmode}). Susceptible players ($S_i$) are infected at rate $\Lambda$; an infected player ($I_i$) returns to $S_i$ after the episode or dies ($G_i$) if its level is low; players also die from other causes at rate $\mu$ and return from the graveyard at rate $\sigma$. NPCs never die.}
\label{fig:wm}
\end{figure}

This appendix gives the model behind Eq.~(\ref{eq:wm}), the well-mixed counterpart of the equations of Section~\ref{sec:model}: players and NPCs are spread uniformly over the city, and every infected character, player or NPC, reaches every susceptible one at the same rate $\beta$. Players are split into level groups $i$, with $N_i = w_i N_p$ players in group $i$, where $w_i$ is the online level mix. Each group has susceptible ($S_i$), infected ($I_i$) and dead ($G_i$, for graveyard) players; NPCs are only susceptible ($S_n$) or infected ($I_n$). Figure~\ref{fig:wm} shows the transitions, which follow the life cycle of Fig.~\ref{fig:cycle}:
\begin{equation}
\begin{aligned}
  \dot S_i &= -\Lambda S_i + (1-\delta_i)\,I_i/\tau_i - \mu S_i + \sigma G_i, &
  \dot S_n &= -\Lambda S_n + I_n/\tau,\\
  \dot I_i &= \Lambda S_i - I_i/\tau_i, &
  \dot I_n &= \Lambda S_n - I_n/\tau,\\
  \dot G_i &= \mu S_i + \delta_i\,I_i/\tau_i - \sigma G_i ,
\end{aligned}
\label{eq:wmode}
\end{equation}
with force of infection
\begin{equation}
  \Lambda = \beta\Bigl(\sum_j I_j + I_n\Bigr), \qquad \beta = \frac{\nu\pi r^{2}p}{A}.
  \label{eq:wmforce}
\end{equation}
Here $\beta$ is the rate at which one infected character hits a given susceptible one, when both are placed at random in the city; $\tau_i = \min\{\tau, x(\ell_i)/d\}$, and $\delta_i = 1$ for the groups that die within one episode.

\paragraph{Disease-free state} Without infection, deaths from other causes and returns from the graveyard balance, $\mu S_i = \sigma G_i$, so that
\begin{equation}
  S_i^{\ast} = \Av N_i, \qquad G_i^{\ast} = (1-\Av)N_i, \qquad S_n^{\ast} = N_n, \qquad \Av = \frac{\sigma}{\sigma+\mu} = 0.833 .
\end{equation}

\paragraph{Next-generation matrix} Linearising around this state, with the infected compartments $(I_1,\dots,I_m,I_n)$ as types, new infections are $F_{jk} = \beta S_j^{\ast}$ and losses are $V = \mathrm{diag}(1/\tau_1,\dots,1/\tau_m,1/\tau)$~\cite{diekmann1990,vandendriessche2002}. The next-generation matrix
\begin{equation}
  K_{jk} = (FV^{-1})_{jk} = \beta\,S_j^{\ast}\,\tau_k
\end{equation}
has rank one: every infected character produces new cases in the same proportions, set by the number of susceptibles of each type, whatever its own type. Its spectral radius is its trace,
\begin{equation}
  \Rz^{\rm wm} = \beta\Bigl(\sum_i \Av N_i\tau_i + N_n\tau\Bigr) = \beta\,\bigl(\Av N_p\langle\tau\rangle + N_n\tau\bigr),
  \qquad \langle\tau\rangle = \sum_i w_i\tau_i ,
\end{equation}
which is Eq.~(\ref{eq:wm}). The disease-free state is stable when $\Rz^{\rm wm} < 1$ and unstable when $\Rz^{\rm wm} > 1$~\cite{vandendriessche2002}.

\paragraph{What the well-mixed model predicts} With the values of Table~\ref{tab:par}, $\beta = 1.50\times10^{-4}$~s$^{-1}$. The players contribute $\Av N_p\langle\tau\rangle = 1{,}238$~s and the NPCs $N_n\tau = 456$~s, so $\Rz^{\rm wm} = 0.254$, 73\% of it from the players; the players alone give $0.185$. Since $\Rz^{\rm wm}$ is proportional to the number of hosts and inversely proportional to the area, the threshold $\Rz^{\rm wm} = 1$ needs either $N_p \approx 2{,}040$ players, five times the mean population of Ironforge, or the same characters packed into $2.7\times10^{5}$~yd$^{2}$, a quarter of the city.

The same result can be read as a distance. Weighting each player by the fraction of the four seconds that it stays infectious, the city holds $\Av N_p\langle\tau\rangle/\tau + N_n = 424$ effective hosts, a density $\rho_{\rm eff} = 4.0\times10^{-4}$~yd$^{-2}$. Since $\Rz^{\rm wm} = \rho_{\rm eff}/\rho^{\ast}$ with $\rho^{\ast} = 1/(\nu\pi r^{2}p\tau)$, and the mean distance to the nearest neighbour in a uniform random arrangement is $1/(2\sqrt{\rho})$, the threshold corresponds to a mean spacing $d_c = (r/2)\sqrt{\pi\nu p\tau} = 12.5$~yd, whereas the hosts of a uniform Ironforge would stand $25$~yd apart, and $\Rz^{\rm wm} = (d_c/d)^{2}$.

The conclusion does not depend on the uncertain inputs. With full healing, so that every player carries the effect for the whole four seconds, $\Rz^{\rm wm} = 0.27$; with twice or four times as many NPCs, $0.32$ and $0.46$; with both full healing and four times as many NPCs, $0.47$. A uniform Ironforge stays below threshold in all cases.
\end{document}